\documentclass[article,reprint,superscriptaddress,longbibliography]{revtex4-1}
\usepackage{graphicx}
\usepackage{dcolumn}
\usepackage{bm}
\usepackage{hyperref} 
\usepackage{breakurl}
\usepackage{multirow}
\usepackage{enumitem}
\usepackage{color}
\usepackage[pagewise]{lineno}

\setcitestyle{super} 

\begin{document}

\title{Josephson diode effect in an artificially asymmetric superconducting interferometer}

\author{Yupeng Li}
      \email{physyupengli@hznu.edu.cn}
      \affiliation{Hangzhou Key Laboratory of Quantum Matter, School of Physics, Hangzhou Normal University, Hangzhou 311121, China}

\author{Anqi Wang}
      \affiliation{Beijing National Laboratory for Condensed Matter Physics, Institute of Physics, Chinese Academy of Sciences, Beijing 100190, China}

\author{Yu Hong}
      \affiliation{Beijing National Laboratory for Condensed Matter Physics, Institute of Physics, Chinese Academy of Sciences, Beijing 100190, China}
      \affiliation{School of Physical Sciences, University of Chinese Academy of Sciences, Beijing 100049, China}

\author{Zhiyuan Zhang}
      \affiliation{Beijing National Laboratory for Condensed Matter Physics, Institute of Physics, Chinese Academy of Sciences, Beijing 100190, China}
      \affiliation{School of Physical Sciences, University of Chinese Academy of Sciences, Beijing 100049, China}

\author{Dayu Yan}
      \affiliation{Beijing National Laboratory for Condensed Matter Physics, Institute of Physics, Chinese Academy of Sciences, Beijing 100190, China}

\author{Xingchen Guo}
      \affiliation{Beijing National Laboratory for Condensed Matter Physics, Institute of Physics, Chinese Academy of Sciences, Beijing 100190, China}
      \affiliation{School of Physical Sciences, University of Chinese Academy of Sciences, Beijing 100049, China}

\author{Xiaofan Shi}
      \affiliation{Beijing National Laboratory for Condensed Matter Physics, Institute of Physics, Chinese Academy of Sciences, Beijing 100190, China}
      \affiliation{School of Physical Sciences, University of Chinese Academy of Sciences, Beijing 100049, China}

\author{Xiao Deng}
      \affiliation{Beijing National Laboratory for Condensed Matter Physics, Institute of Physics, Chinese Academy of Sciences, Beijing 100190, China}
      \affiliation{School of Physical Sciences, University of Chinese Academy of Sciences, Beijing 100049, China}

\author{Ziwei Dou}
      \affiliation{Beijing National Laboratory for Condensed Matter Physics, Institute of Physics, Chinese Academy of Sciences, Beijing 100190, China}

\author{Guangtong Liu}
      \affiliation{Beijing National Laboratory for Condensed Matter Physics, Institute of Physics, Chinese Academy of Sciences, Beijing 100190, China}
      \affiliation{Songshan Lake Materials Laboratory, Dongguan 523808, China}

\author{Fanming Qu}
      \affiliation{Beijing National Laboratory for Condensed Matter Physics, Institute of Physics, Chinese Academy of Sciences, Beijing 100190, China}
      \affiliation{School of Physical Sciences, University of Chinese Academy of Sciences, Beijing 100049, China}
      \affiliation{Songshan Lake Materials Laboratory, Dongguan 523808, China}

\author{Youguo Shi}
      \affiliation{Beijing National Laboratory for Condensed Matter Physics, Institute of Physics, Chinese Academy of Sciences, Beijing 100190, China}
      \affiliation{Songshan Lake Materials Laboratory, Dongguan 523808, China}

\author{Li Lu}
      \affiliation{Beijing National Laboratory for Condensed Matter Physics, Institute of Physics, Chinese Academy of Sciences, Beijing 100190, China}
      \affiliation{School of Physical Sciences, University of Chinese Academy of Sciences, Beijing 100049, China}
      \affiliation{Songshan Lake Materials Laboratory, Dongguan 523808, China}

\author{Jie Shen}
      \email{shenjie@iphy.ac.cn}
      \affiliation{Beijing National Laboratory for Condensed Matter Physics, Institute of Physics, Chinese Academy of Sciences, Beijing 100190, China}
      \affiliation{Songshan Lake Materials Laboratory, Dongguan 523808, China}
      \affiliation{Beijing Academy of Quantum Information Sciences, Beijing 100193, China}

\begin{abstract}
Since the discovery of the superconducting/Josephson diode effect (SDE/JDE), substantial research efforts have been directed toward performance enhancement and practical application exploration.
While promising, the SDE's transition to widespread use depends on solving key challenges related to performance stability, controllability, and fabrication simplicity.
In this study, we demonstrate a facile yet effective strategy to realizing the JDE in an engineered asymmetric superconducting interferometer. This interferometer incorporates two Josephson junctions with an intentionally designed width asymmetry to break inversion symmetry, thereby simplifying the fabrication process. The JDE is efficiently induced under a small external magnetic field.
Crucially, another essential condition for the JDE - the presence of higher-order harmonics in the current-phase relation (CPR) - is easily generated within these junctions. This is unambiguously detected via microwave irradiation experiments through the observation of half-integer Shapiro steps.
The evolution of the JDE under microwave irradiation is systematically studied, offering valuable insights into its potential applications under such conditions.
By combining a streamlined device design with comprehensive microwave analysis, this work presents an effective strategy for realizing the JDE, underscoring its potential for future superconducting quantum electronics.
\end{abstract}

\maketitle

\section{Introduction}

The superconducting/Josephson diode effect (SDE/JDE) have become a hot spot in condensed matter physics. Following the experimental observation of SDE across a diverse range of materials and systems \cite{NbTaVSDE_AndoF_nature2020,NiTe2JDE_PalB_NP2022,Y3Fe5O12FFJDE_JeonKR_NM2022,CsVSbSDE_Nature2024,
NbSe2SCE_BauriedlL_NC2022,InSbFlakeJDE_NanoL2022,NbVCoVTaFFSDE_NN2022,InAsSQUID_PRR2023,
JDEInGaAs3terminal_NC2023,2DgasSQUIDdiode_arXiv2023,Nb3Cl8FFSDE_WH_Nature2022,
FieldfreeSDE_NC2022,VFilm_HouYS_PRL2023,SvortexDE_NC2023,JDEmageticAtton_TrahmsM_nature2023,
DiamagneticSDE_SundareshA_NC2023,ZFSDE_SXFarxiv2025,ThermalSDE_NN2026,SDEreview_NRP2023},
extensive studies have been conducted to uncover its underlying mechanisms.
Consequently, the SDE serves as a valuable tool for probing fundamental microscopic phenomena, such as Rashba spin-orbit coupling (SOC) \cite{NbTaVSDE_AndoF_nature2020,InSbFlakeJDE_NanoL2022}, Ising SOC \cite{NbSe2SCE_BauriedlL_NC2022}, finite-momentum superconducting pairing \cite{NiTe2JDE_PalB_NP2022}, and chiral physics \cite{CsVSbSDE_Nature2024} or time-reversal symmetry breaking \cite{ThreeGrapheneFFSDE_LinJXZ_NP2022,JDEintwistBilayerGra_NC2023,HTCjde_NM2024,HTCsde_NC2025,
FeTeSeZFjde_ACSnano2024}.
Beyond its fundamental value, SDE holds substantial promise for applications in low-temperature electronics,
including superconducting rectifiers and noise filtering devices \cite{SDErectifier_NE15,MicoWaveSDE_NP2025,SDElogic_AM2025}.
The development of novel electronic devices based on these effects remains an important research direction, particularly compelling given the poor performance of conventional semiconductor p-n junctions at cryogenic temperatures.
However, before SDE can achieve widespread practical adoption, key challenges related to device stability, controllability, manufacturability, and ease of operation must be systematically addressed.

In this work, we investigate and optimize the JDE based on an asymmetric superconducting quantum interference device (SQUID), systematically studying its response under microwave irradiation due to the application potential of SDE under microwave \cite{MicoWaveSDE_NP2025,CsV3Sb5Microwave_NN2026}.
The underlying mechanism hinges on three essential conditions supported by prior studies \cite{JDETa2Pd3Te5_arXiv2023,InAsSQUID_PRR2023,FDEinSI_Constanti_PRL2022}: (1) asymmetry in the critical supercurrents of the two Josephson junctions, (2) the presence of higher-order harmonics in the current-phase relation (CPR), and (3) the application of an external magnetic field. These conditions are readily satisfied in superconductor-normal metal-superconductor (SNS) junctions, where higher-order harmonics can be efficiently generated, and the required magnetic fields remain small and experimentally convenient.
To achieve the inversion-symmetry breaking required for asymmetric supercurrents, we fabricate a SQUID on a Ta$_{2}$Pd$_{3}$Te$_{5}$ \cite{Ta2Pd3Te5ExcitionEdge_np25,Ta2Pd3Te5QSH_GZP_PRB21,JDETa2Pd3Te5_arXiv2023,Ta2Pd3Te5LL_NC2023,Ta2Pd3Te5ExcitionIn_PRX2024,
Ta2Pd3Te5ExcitionIn2_PRX2024,Ta2Pd3Te5thermometer_npjQM2026,Ta2Pd3Te5LL_arxiv2025,
Ta2Pd3Te5presureSC_JACS2024} flake with two Josephson junctions of different widths, as shown in Figs. 1(a) and 1(b). To establish a dominant supercurrent path through the bulk and mitigate the contribution of edge states \cite{Ta2Pd3Te5LL_NC2023,JDETa2Pd3Te5_arXiv2023,Ta2Pd3Te5ExcitionEdge_np25}, we implement two key modifications in the device. First, we employ an extended annealing process that drives the interdiffusion of metal (Ti/Al) from the electrodes into the flake and Josephson junctions. Second, we increase the distance [$w_{3}$, see Fig. 1(b)] between two Josephson junctions. These modifications collectively promote bulk-mediated supercurrent transport.

\begin{figure*}[!thb]
\begin{center}
\includegraphics[width=6.5in]{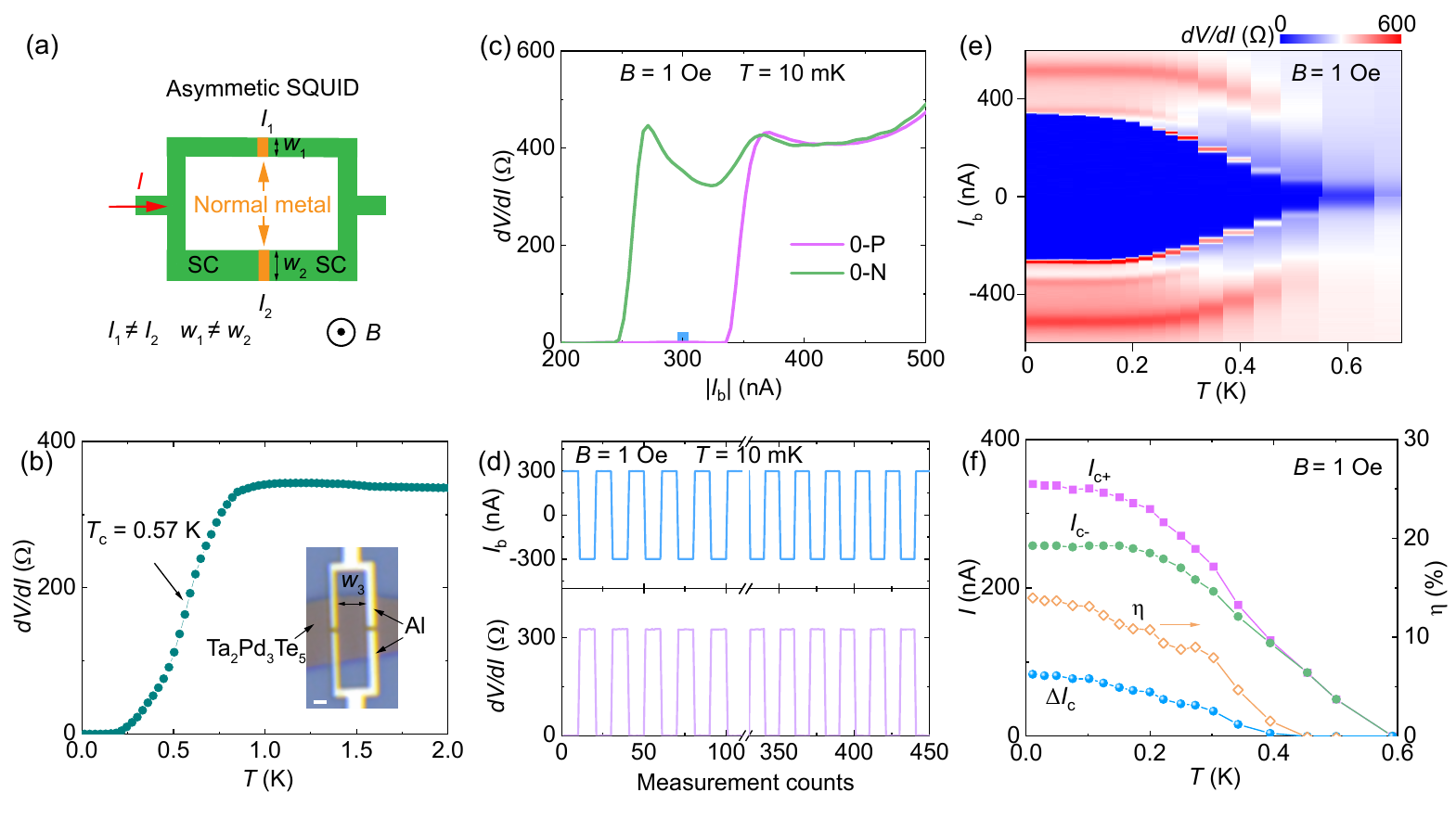}
\end{center}
\caption{\label{Fig1}
(a) Asymmetric SQUID fabricated from two Josephson junctions with engineered width difference.
(b) Temperature-dependent resistance of the asymmetric SQUID, showing $T_c$ = 0.57 K.
Inset: optical micrograph of the device; scale bar corresponds to 1 $\mu$m.
(c) $R-\left|I_{b}\right|$ curves for positive and negative current sweeps at $B$ = 1 Oe and 10 mK, demonstrating clear JDE.
(d) Alternating switching between the superconducting and normal-resistance states at the position marked by the blue bar in (c).
(e) $dV/dI$ map as a function of $I_b$ and $T$ at $B$ = 1 Oe.
(f) Temperature dependence of $I_{c+}$, $I_{c-}$, $\Delta I_{c}$ and $\eta$ at $B$ = 1 Oe.
    }
\end{figure*}

In Sec. II, we present the experimental results. In this section, we first describe the geometry of the asymmetric SQUID and show the JDE as a function of temperature and magnetic field. Next, we measure Shapiro steps at various frequencies to select an appropriate frequency for obtaining clear fractional Shapiro steps. Then, we present the power-dependent and magnetic-field-dependent Shapiro steps along with the JDE. Finally, we end with the conclusion in Sec. III. The experimental details are provided in the supporting materials.

\begin{figure}[!thb]
\begin{center}
\includegraphics[width=3.0in]{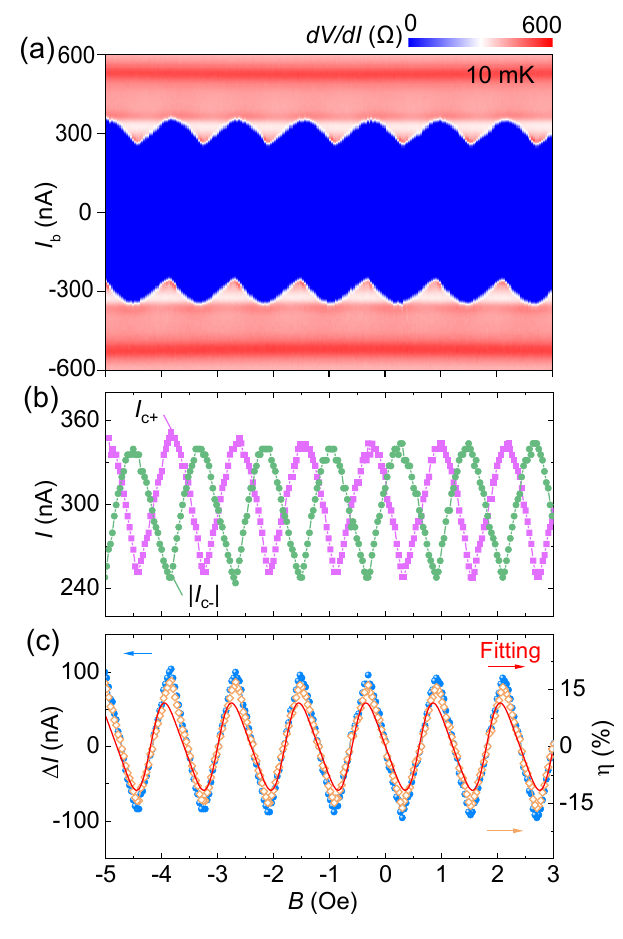}
\end{center}
\caption{\label{Fig2}
(a) Interference pattern of the asymmetric SQUID measured at 10 mK.
(b) $B$-dependent $I_{c+}$ and $\left|I_{c-}\right|$.
The switching currents $I_{c+}$ and $I_{c-}$ are defined at approximately $\sim$ 20\% of normal-state resistance.
(c) Non-reciprocal critical supercurrent $\Delta I_{c}$,
superconducting diode efficiency $\eta$ and fitted $\eta$ (read line) as a function of $B$.
}
\end{figure}

\section{Results}

\subsection{Josephson diode effect}

The asymmetric SQUID is formed by two Josephson junctions with different widths, schematically illustrated in Fig. 1(a) and shown in the optical micrograph inset of Fig. 1(b). Figure 1(b) shows the superconducting transition temperature $T_{c} = 0.57$ K, defined as the point where the resistance drops to 50\% of its normal-state value. The $I-V$ curve exhibits a nonzero transparency (supplementary Fig. S1 \cite{SIasymSQUID_PRB2026}),
supporting the presence of high-order harmonics or Andreev bound states \cite{ABS_PRL1991,BKTtranmision_PRB1982,ABS_PTRSA2018}. A hallmark of the JDE in this interferometer is the clear asymmetry between the zero-to-positive switching current $I_{c+}$ and the absolute value of the zero-to-negative switching current $|I_{c-}|$, as evidenced in Fig. 1(c). Superconducting half-wave rectification behavior is demonstrated in Fig. 1(d), where switching between the `on' (superconducting) and `off' (normal) states is achieved by applying an alternating current bias of $I_b = \pm 300$ nA at $B$ = 1 Oe and 10 mK.
The corresponding switching power, estimated as $I_b^2 R_N$, is approximately 29.3 pW,
indicating extremely low power consumption.

Figure 1(e) displays the $dV/dI$ map as a function of $I_b$ and temperature.
The evolution of the positive and negative critical supercurrents, $I_{c+}$ and $\left|I_{c-}\right|$, extracted from Fig. 1(e), demonstrates that non-reciprocal critical supercurrent $\Delta I_c = I_{c+} - \left|I_{c-}\right|$ decreases monotonically with increasing temperature and vanishes before superconductivity is fully suppressed.
This phenomenon arises from the gradual suppression of higher-order harmonics in the CPR as the temperature approaches $T_c$ \cite{JDETa2Pd3Te5_arXiv2023,Al2DEG_BaumgartnerC_NN2022}.
The JDE efficiency, quantified by $\eta = (I_{c+} - \left|I_{c-}\right|)/(I_{c+} + \left|I_{c-}\right|)$, reaches a maximum value of 14\% at low temperatures.

\begin{figure}
\includegraphics[width=3.5in]{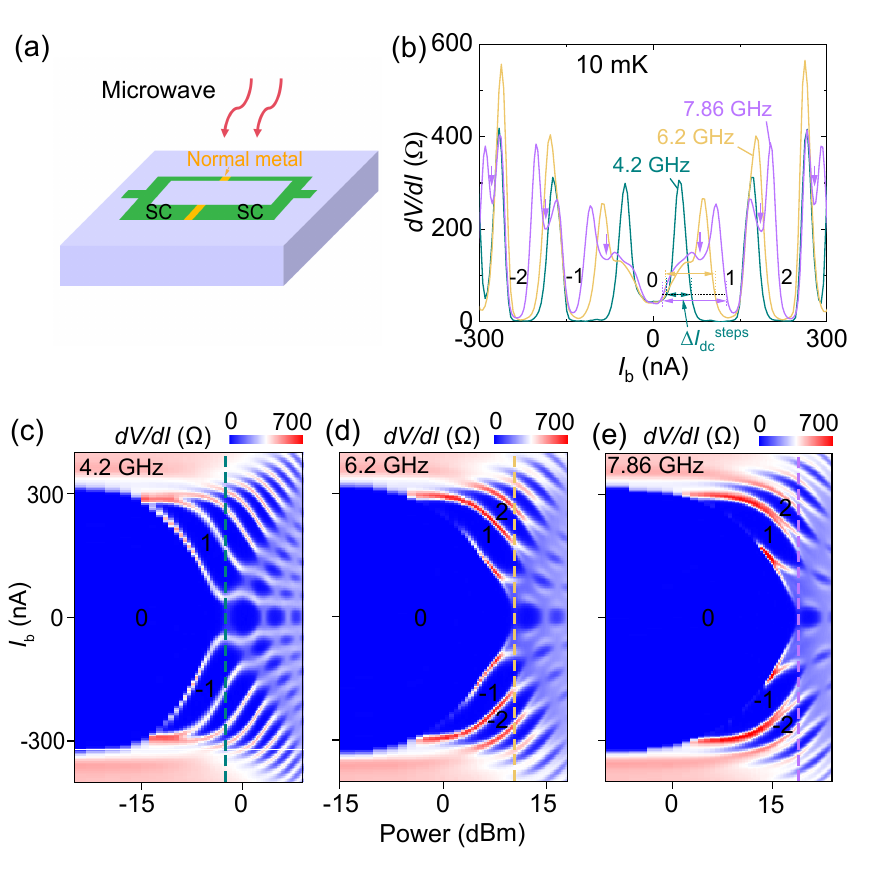}
\caption{\label{Fig2}
(a) Schematic of microwave irradiation applied to the asymmetric SQUID.
(b) $dV/dI$ as a function of microwave frequencies of 4.2 GHz, 6.2 GHz, and 7.86 GHz, extracted along the dashed lines in the maps (c)-(e). $\Delta I_{dc}^{steps}$ is extracted based on the position of blacked dashed line.
(c-e) $dV/dI$ maps as functions of microwave power and $I_b$ at the different frequencies.}
\end{figure}

Figure 2(a) displays the $dV/dI$ map measured at 10 mK as a function of both $I_b$ and $B$, revealing a characteristic SQUID-like interference pattern. From this pattern, $I_{c+}$ and $I_{c-}$ are extracted, demonstrating a periodic asymmetry between $I_{c+}$ and $|I_{c-}|$, as shown in Fig. 2(b). The oscillatory behavior of $\Delta I_c$ indicates the existence of interfering JDE \cite{JDETa2Pd3Te5_arXiv2023}.
In Fig. 2(c), the maximum diode efficiency $\eta$ reaches 17\%.
To consider the effect of self-inductance, the geometric inductance $L_{g}$ is $\sim$ 10 pH for the equivalent rectangle SQUID \cite{grover2004inductance}, while the kinetic inductance $L_{k}$ is nearly 32 pH \cite{KineticInductance_Nanotech2010,JDETa2Pd3Te5_arXiv2023}. The critical current $I_{c}$ is $\sim$ 320 nA at zero magnetic field. With $L\cdot I_{c}/\Phi_{0} \sim 6.5 \times 10^{-3}$, the inductance here can be neglected.

A minimal model consisting of two JJs connected in parallel provides an approximate description of the JDE in this interferometer \cite{FDEinSI_Constanti_PRL2022,JDETa2Pd3Te5_arXiv2023}.
In this model, the first and second harmonic contributions to the CPR are considered.
The total supercurrent is expressed as
$I (\varphi,\phi/\phi_{0}) =
\sum_{1}^{n = 2} I_{n}sin(\varphi + 2\pi\zeta_{n}\phi/\phi_{0}) + \alpha_{n}I_{n}sin(2\varphi + 4\pi\zeta_{n}\phi/\phi_{0})$,
where $\varphi$ denotes the superconducting phase difference across the junction,
$I_{n}$ ($\alpha_{n}I_{n}$) is the amplitude of the first (second) harmonic component for the $n$th JJ,
$\alpha_{n}$ is the ratio of the second harmonic to the first harmonic amplitude, and $\zeta_{n}$ is the modified ratio ($\zeta_{1}$ = 0, $\zeta_{2}$ = 1).
The magnetic flux threading the loop is $\phi$, and $\phi_{0} = h/2e$ is the flux quantum.
To describe the experimental data in Fig. 2(c), the parameters $I_{1}$ = 54 nA, $I_{2}$ = 168 nA, $\alpha_{1}$ = 0.1 and $\alpha_{2}$ = 0.97 are used, and the fitting (red line) yields only a rough approximation due to the large number of parameters. Minor discrepancies persist, likely because only the first two harmonic terms are retained in the CPR and because the fabricated SQUID deviates from an ideal asymmetric configuration owing to considerable simplifications in the device design.
Therefore, the asymmetric SQUID pattern indicates that the two non-identical Josephson junctions can indeed give rise to a Josephson diode \cite{FDEinSI_Constanti_PRL2022}, which can also be observed in another device in supplementary Fig. S3 \cite{SIasymSQUID_PRB2026}.


\begin{figure*}[!thb]
\begin{center}
\includegraphics[width=7in]{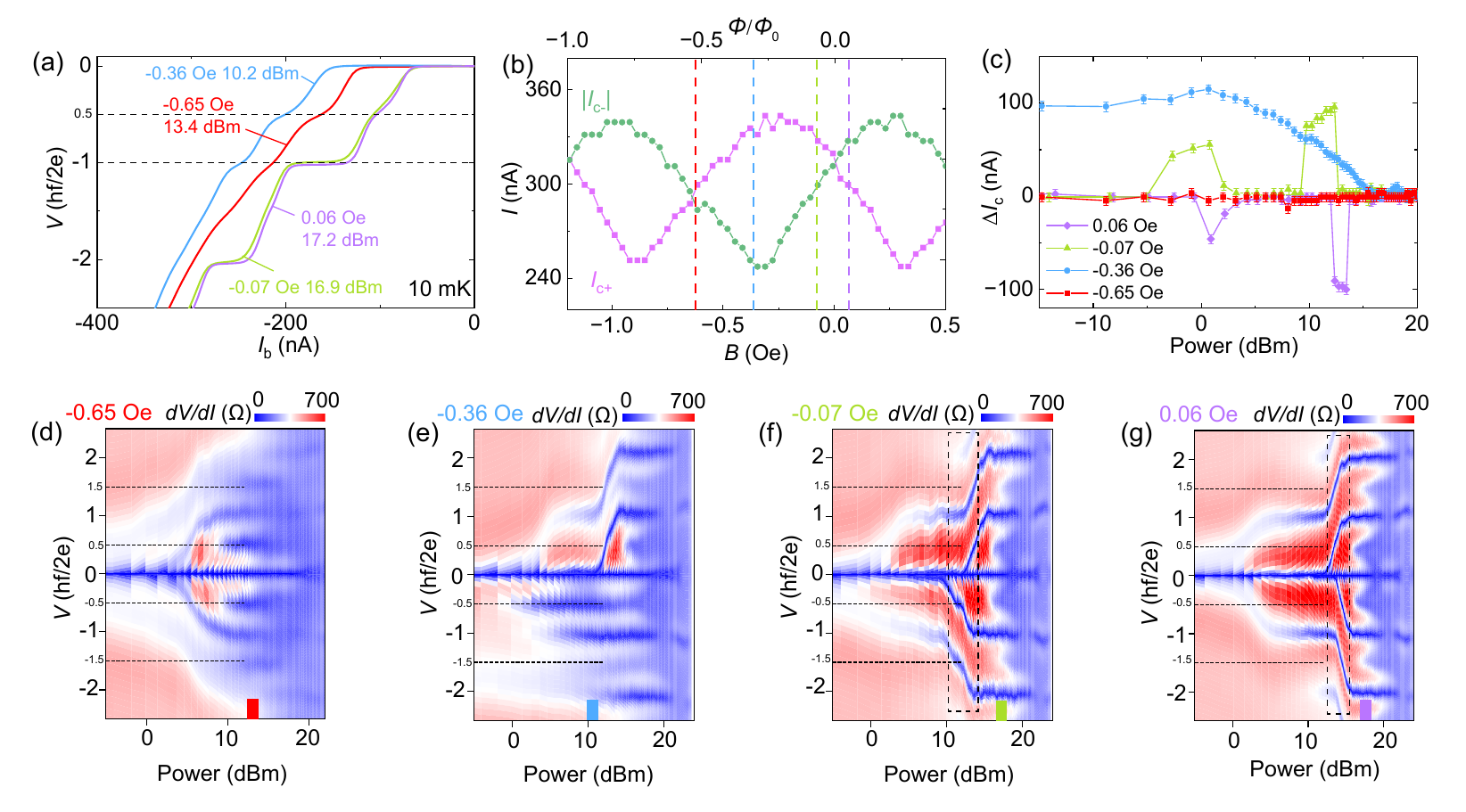}
\end{center}
\caption{\label{Fig4}
(a) Integral and fractional Shapiro steps observed as a function of $I_{b}$ at the corresponding microwave power and magnetic field.
(b) Enlarged view of Fig. 2(b). Dashed lines indicate the magnetic-field positions at which microwave irradiation measurements are performed in Figs. 4(d)-(k).
(c) Microwave-power dependence of $\Delta I_{c}$ under varying microwave power.
(d-k) Color maps of $dV/dI$ and normalized $V$ as functions of microwave power at the magnetic fields specified in (b). All data are acquired at a frequency of 7.86 GHz and a base temperature of 10 mK.
 }
\end{figure*}

\subsection{Microwave irradiation experiment}

To check the essential condition for the JDE in the device, namely the presence of higher-order harmonics in the CPR, we performed detailed microwave irradiation experiments.
A schematic of the experimental configuration is shown in Fig. 3(a).
The dependence of $dV/dI$ on the bias current $I_b$ [Fig. 3(b)] are acquired at different microwave frequencies ($f$), as indicated by the distinct colored dashed lines in Figs. 3(c)-(e).
Figure 3(b) reveals that with increasing microwave frequency, the spacing ($\Delta I_{dc}^{steps}$, marked by arrows between dashed lines) between consecutive integer Shapiro steps widens, which enhances the visibility and resolution of the fractional steps. Notably, well-defined valleys corresponding to half-integer Shapiro steps (HISSs) emerge (marked by violet arrows). This behavior arises because $\Delta I_{dc}^{steps}$ is related to the reduced frequency $\omega = \phi_{0}f/2\pi RI_{c}$ \cite{FractionalShapiro_PRB2020,JDETa2Pd3Te5_arXiv2023}, where $h$ is the Planck constant and $e$ is the elementary charge. The observed half-integer Shapiro steps serve as a direct signature of significant second-order harmonics in the CPR.
A frequency-induced weakening of the boundary between the 0th and $\pm1$st Shapiro steps is visible over a range of microwave power, as shown in Figs. 3(c)-(e). The similar effect has been reported previously \cite{ACJoseph_PRB2016,DiodeShapiro_PRB2025} and may be attributed to a non-intrinsic phenomenon caused by AC current measurement. Our study does not focus on this effect, which maybe need further study.

To further investigate the HISSs and the microwave power dependence of the JDE, measurements were conducted at a relatively high microwave frequency of 7.86 GHz, as summarized in Fig. 4. Figs. 4(a) demonstrates that signatures of HISSs emerge at various magnetic fields, which are clearly marked in the corresponding $dV/dI$ maps in Figs. 4(d)-(g) (supplementary Fig. S2 \cite{SIasymSQUID_PRB2026}). The associated valley features, indicative of these steps, are highlighted by arrows and explicitly labeled. The HISSs are most pronounced at a magnetic flux near -1/2 $\phi_{0}$ [corresponding to $B$ $\sim$ -0.65 Oe in Fig. 4(b)], which is attributed to the suppression of the first harmonic component in the CPR and the concomitant emergence of the second harmonic as the importance contribution.
These observations provide direct evidence for the presence of a significant second harmonic in the CPR, which is one of the key prerequisites for the JDE in an asymmetric SQUID, in agreement with prior theoretical and experimental studies \cite{JDETa2Pd3Te5_arXiv2023,FDEinSI_Constanti_PRL2022,JDESQUID_Fominov_PRB2022}.

\begin{figure*}[!thb]
\begin{center}
\includegraphics[width=7in]{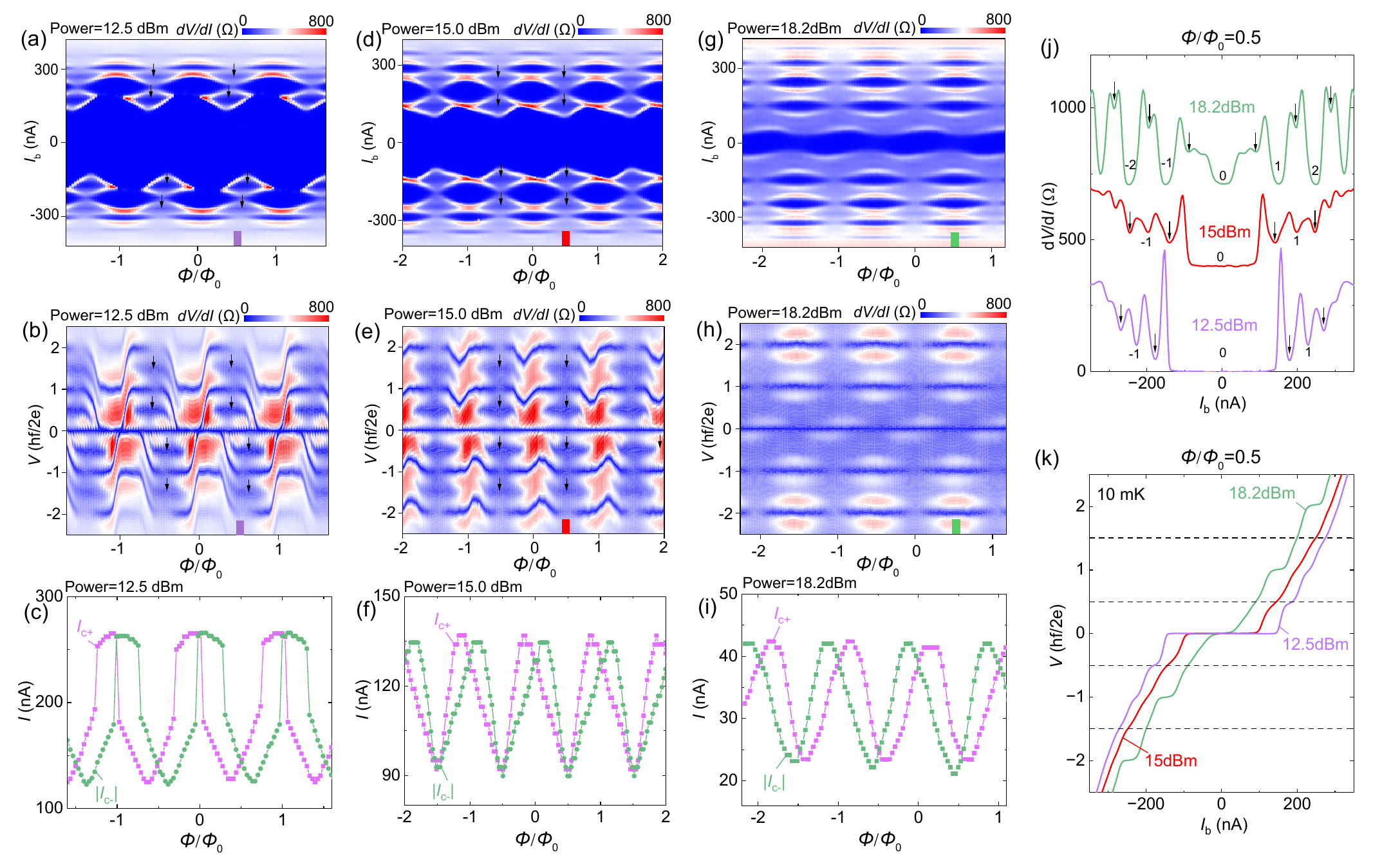}
\end{center}
\caption{\label{Fig4}
(a,b) $dV/dI$ map as a function of magnetic flux and $I_b$ (a) or $V$ (b) at 12.5 dBm, $f$ = 7.86 GHz and 10 mK.
(d,e) $dV/dI$ map as a function of magnetic flux and $I_b$ (d) or $V$ (e) at 15.0 dBm.
(g,h) $dV/dI$ map as a function of magnetic flux and $I_b$ (g) or $V$ (h) at 18.2 dBm.
(c,f,i) Magnetic-flux dependence of $I_{c+}$ and $I_{c-}$ at 12.5 dBm, 15.0 dBm and 18.2 dBm, respectively.
(j,k) $I_b$-dependent $dV/dI$ (or $V$) at different microwave power.
    }
\label{Fig4}
\end{figure*}

The microwave power dependence of the JDE is summarized in Fig. 4(c). The corresponding values of the nonreciprocal critical current, $I_{c}$, were extracted at the start of the resistance increase in supplementary Fig. S2 \cite{SIasymSQUID_PRB2026}. At $B$ = -0.65 Oe (red scatters), corresponding to a magnetic flux near -1/2 $\phi_{0}$ [Fig. 4(b)], no diode effect is observed over the measured microwave power range.
This absence aligns with the expected suppression of the JDE near half-integer flux quanta, as previously explained. In contrast, a pronounced maximum in $\Delta I_{c}$ emerges at $B$ = -0.36 Oe. This maximum remains stable at lower microwave powers but gradually diminishes at higher microwave power levels. Near the zero magnetic flux ($B$ = -0.07 Oe and 0.06 Oe), the $dV/dI$ maps exhibit nearly antisymmetric patterns [Figs. 4(f) and 4(g) or supplementary Fig. S2(a) and  S2(b) \cite{SIasymSQUID_PRB2026}], and the corresponding $\Delta I_{c}$ displays a discontinuous behavior [Fig. 4(c) or Fig. 5(c)], which is also a non-intrinsic effect as mentioned previously.

Figure 5 presents a systematic study of the magnetic-flux-dependent evolution of HISSs and JDE through a series of $dV/dI$ color maps, measured at microwave power levels of 12.5, 15.0, and 18.2 dBm.
At the lowest power of 12.5 dBm, the HISSs emerge within a transition region between adjacent integer steps, exhibiting non-canonical step features typically outlined by dashed boxes in Figs. 4(e) and 4(g).
As the microwave power increases to 15.0 dBm [Figs. 5(d) and 5(e)], well-defined HISSs become clearly visible. These steps demonstrate pronounced modulation with the applied magnetic field and display characteristic signatures near half-integer flux quanta, consistent with prior studies on similar systems \cite{JDETa2Pd3Te5_arXiv2023}. At the higher power of 18.2 dBm [Figs. 5(g) and 5(h)], the amplitude of the HISSs becomes significantly attenuated.
To observe this evolution clearly, line cuts extracted at a magnetic flux of 1/2 $\phi_{0}$ from Figs. 5(a), 5(d), and 5(g) are compiled in Fig. 5(j). The valleys highlighted by black arrows in these line cuts correspond directly to the HISSs. The corresponding current-voltage ($I-V$) characteristics are presented in Fig. 5(k).

The evolution of the magnetic-flux-dependent JDE under varying microwave power is present in Figs. 5(c), 5(f) and 5(i). In the transition range at 12.5 dBm, the $I_{c}$ exhibits a pronounced enhancement in proximity to integer magnetic flux quanta, analogous to the abrupt increase in $\Delta I_{c}$ above 10 dBm [green and violet scatters in Fig. 4(c)]. This anomalous response is attributed to non-canonical features due to the missing of the boundary between the 0th and $\pm1$st Shapiro steps. By contrast, within the stable range at 15 dBm, a well-defined canonical JDE clearly emerges, as demonstrated in Fig. 5(f). Moreover, although the minimum values of $\left|I_{c+}\right|$ and $\left|I_{c-}\right|$ are equal at 15 dBm, they exhibit substantial asymmetry at the other two microwave power levels [Figs. 5(c) and 5(i)], suggesting that the harmonic content of the CPR may be modulated by microwave power.

\section{Discussion}

This work presents a feasible approach to realizing the JDE in an asymmetric superconducting interferometer, by deliberately engineering two SNS junctions with geometric asymmetry. Compared to interferometers that rely on edge states \cite{JDETa2Pd3Te5_arXiv2023} or gate tuning \cite{InAsSQUID_PRR2023} for symmetry breaking, the present design is relatively simple while still realizing an effective JDE. Additionally, although this mechanism possesses a certain degree of universality, the core materials or devices should be carefully designed to further streamline the fabrication process and enhance performance.
Devices with large inductance \cite{BilayerGraJDE_NN2022} or broken time-reversal symmetry \cite{Cd3As2noBJDE_PRB2024} may also give rise to another unconventional JDE, which would coexist with the mechanism of this work and consequently affect the resulting JDE.
Therefore, if the JDE is designed based on the mechanism of this work, the applicable materials are suggested to use a normal-metal-like N layer in SNS junctions to obtain the intrinsic JDE, while the inductance should be kept small.

Moreover, the response of the JDE under microwave irradiation is systematically investigated, with its evolution meticulously characterized as a function of both the applied microwave power and the external magnetic field. This response represents an important feature for potential applications in quantum information circuits, where microwaves are commonly employed.
Furthermore, it is concluded that the existence of HISSs - whose detection requires specific, finely tuned conditions involving microwave frequency, power, and magnetic field - is confirmed, along with the presence of a second harmonic in the CPR.

\vspace{3ex}

\section*{Acknowledgements}

This work was supported by the Zhejiang Provincial Natural Science Foundation of China (Grant No. LMS26A040010), 
the Beijing Natural Science Foundation (Grant No. JQ23022), 
the National Natural Science Foundation of China (Grant Nos. 12404154),
the Major Research Plan of the National Natural Science Foundation of China (Grant Nos. 92365302),
the National Key Research and Development Program of China (Grant Nos. 2023YFA1607400and 2024YFA1613200),
the HZNU scientific research and innovation team project (No. TD2025013),
the Strategic Priority Research Program of Chinese Academy of Sciences (Grant No. XDB33000000),
the Beijing National Laboratory for Condensed Matter Physics (Grant No. 2025BNLCMPKF013).
A portion of this work was carried out at the Synergetic Extreme Condition User Facility (SECUF).

\section*{Data Availability}

The data that support the findings of this study are available
from the corresponding author upon reasonable request.


%

\end{document}